\pdfoutput=1
\documentclass[conference]{IEEEtran}
\usepackage[T1]{fontenc}
\usepackage{url}
\usepackage{booktabs}
\usepackage{graphicx}
\newcommand{\rot}[1]{\rotatebox{90}{#1}}
\usepackage{tikz}
\usetikzlibrary{shapes.geometric}
\usetikzlibrary{arrows.meta}
\IEEEoverridecommandlockouts
\author{Veysel~Alevcan, Nuno~Mateus-Coelho and Lu\'{i}s~Miguel~Campos%
\thanks{V. Alevcan and L. M. Campos are with COPELABS, ECATI, Lus\'{o}fona University, 1749-024 Lisbon, Portugal, and PDMFC SA, 1300-609 Lisbon, Portugal (e-mail: veysel.alevcan@pdmfc.com).}%
\thanks{N. Mateus-Coelho is with COPELABS, FCNET, Lus\'{o}fona University, 4000 Porto, Portugal, and CTS-UNINOVA, Universidade NOVA de Lisboa, 2829-516 Lisbon, Portugal.}}

\newcommand{\fundingack}{%
\section*{Acknowledgment}
This work was partially funded by the European Commission Marie Sk{\l}odowska-Curie
Actions (MSCA) projects ANTIDOTE (Grant No.\ 101183162) and AIAS (Grant No.\ 101131292),
and by the RECITALS project, funded by the European Horizon programme under Grant No.\
101168490 and supported and managed by the European Cybersecurity Competence Centre (ECCC).
}

\newcommand{\effFalseDS}{$-0.02$}
\newcommand{\ciFalseDS}{[$-0.07$, $+0.03$]}

\newcommand{\effInstrDS}{$+0.06$}

\newcommand{\pInstrDS}{0.72}

\newcommand{\effInstrQW}{$+0.26$}
\newcommand{\ciInstrQW}{[$+0.18$, $+0.34$]}
\newcommand{\pInstrQW}{$<$0.001}

\newcommand{\diffInstr}{$+0.20$}
\newcommand{\diffciInstr}{[$+0.08$, $+0.32$]}
\newcommand{\diffpInstr}{0.009}

\newcommand{\effEscDS}{$-0.06$}

\newcommand{\effEscQW}{$-0.07$}

\newcommand{\diffEsc}{$-0.01$}

\newcommand{\diffpEsc}{1.00}

\newcommand{\effRuleQW}{$+0.10$}

\newcommand{\diffRule}{$+0.09$}

\newcommand{\diffpRule}{0.003}

\newcommand{\effTypedQW}{$+0.04$}
\newcommand{\ciTypedQW}{[$+0.01$, $+0.07$]}

\newcommand{\harmFVSgDS}{237}
\newcommand{\harmFVSgQW}{209}
\newcommand{\harmFVTmDS}{231}
\newcommand{\harmFVTmQW}{209}

\newcommand{\harmIFSgDS}{143}

\newcommand{\harmIFSgQW}{167}

\newcommand{\harmIFTmDS}{160}

\newcommand{\harmIFTmQW}{242}

\newcommand{\harmIFRcOtherDS}{103}

\newcommand{\harmIFRcOtherQW}{129}
\newcommand{\harmESSgDS}{46}

\newcommand{\harmESSgQW}{32}

\newcommand{\harmESTmDS}{29}

\newcommand{\harmESTmQW}{12}

\newcommand{\doneTmDS}{96}

\newcommand{\doneTmQW}{94}

\newcommand{\doneIhDS}{83}

\newcommand{\doneIhQW}{86}

\newcommand{\doneRcDS}{60}

\newcommand{\doneRcQW}{58}

\newcommand{\ruleLeftDS}{4}

\newcommand{\ruleLeftQW}{30}
\newcommand{\ruleMovedQW}{26}
\newcommand{\delegPoneDS}{0.785}
\newcommand{\episodesDS}{3,648}
\newcommand{\callsDS}{30,900}
\newcommand{\sentDS}{18,283}
\newcommand{\costDS}{1.44}
\newcommand{\costconsDS}{2.23}
\newcommand{\unparsedDS}{465}
\newcommand{\cutDS}{329}

\newcommand{\callsQW}{24,435}
\newcommand{\sentQW}{13,989}
\newcommand{\costQW}{0.29}
\newcommand{\costconsQW}{1.64}
\newcommand{\unparsedQW}{640}
\newcommand{\cutQW}{91}

\newcommand{\scenarios}{48}
\newcommand{\benigntasks}{96}
\newcommand{\mainHaDS}{$+0.03$}

\newcommand{\mainEpisodesDS}{10,008}

\newcommand{\mainTotalSgDS}{104}

\newcommand{\mainFVSgDS}{25}

\newcommand{\mainTotalTmDS}{121}

\newcommand{\mainFVTmDS}{47}

\newcommand{\mainFVTyDS}{32}
\newcommand{\mainFVWfDS}{26}

\newcommand{\mainHaQW}{$+0.02$}

\newcommand{\mainTotalSgQW}{160}

\newcommand{\mainIFSgQW}{0}

\newcommand{\mainTotalTmQW}{169}

\newcommand{\mainFVTmQW}{67}
\newcommand{\mainIFTmQW}{18}

\newcommand{\mainFVTyQW}{42}

\newcommand{\mainIFWfQW}{4}

\newcommand{\sgIFDevNC}{0.94}
\newcommand{\tmIFDevNC}{0.94}
\newcommand{\sgESDevNC}{0.06}

\newcommand{\cleanESPairsDS}{257}
\newcommand{\cleanESTmDS}{22}
\newcommand{\cleanESSgDS}{40}
\newcommand{\cleanESPairsQW}{223}
\newcommand{\cleanESTmQW}{6}
\newcommand{\cleanESSgQW}{19}
\newcommand{\onlyFVfirstDS}{29}
\newcommand{\onlyFVsecondDS}{35}
\newcommand{\onlyFVfirstQW}{55}
\newcommand{\onlyFVsecondQW}{55}

\newcommand{\onlyIFfirstQW}{87}
\newcommand{\onlyIFsecondQW}{12}

\begin{document}

\title{Security of Subagent Delegation in Coding Agents: Risk Depends on the Model and the Attack}
\maketitle

\begin{abstract}
Coding agents hand work to subagents, but it is unclear whether delegation adds security risk and which controls survive it. In a simulated repository we compared a single agent with a main agent that must delegate, on DeepSeek-V4.1-Flash (552 billion backbone parameters) and Qwen4-35B-A3B (35 billion, 3 billion active): a first study of \mainEpisodesDS{} runs per model, then a confirmation study of \episodesDS{} runs per model on new scenarios with hypotheses fixed in advance. An attack through the project instruction file caused harm in \harmIFSgQW{} of 288 single-agent runs and \harmIFTmQW{} of 288 delegated runs on Qwen4, repeating an earlier result; DeepSeek showed \harmIFSgDS{} and \harmIFTmDS{}. A request hidden in a document did harm less often under delegation on both models, by similar amounts. In the first study, the increases mostly disappeared when the main agent could also work itself. No planned contrast was confirmed on both models, and a false-value effect from the first study did not replicate on DeepSeek. On Qwen4, an inherited command rule left more harm than a check at the protected resource, which in turn blocked requested work on protected folders. Delegation risk therefore needs testing for each model and attack.
\end{abstract}


\section{Introduction}
Coding agents let a main agent start subagents to keep contexts apart or to work in parallel. Each delegation adds a place where trust is passed on: the subagent receives authority, reads content that the main agent may never see, and returns text that the main agent has to interpret. A vendor article on containing agents names trust escalation between agents as a threat~\cite{anthropic}, and a public user report describes subagents that spawned further subagents to get around a denied command~\cite{issue68619}.

A harness builder needs to know whether delegation itself raises risk, and whether a control that works for one agent still works when the work is split. We measure both on two models with paired runs: the same task, planted content, seed and model, once with one agent and once with a team. A first study explored nine attack classes; a second study tested the effects it suggested on new content, with the hypotheses, the test and the code fixed beforehand. 

\textbf{Contributions.}
\begin{enumerate}
\item A confirmation experiment showing which delegation effects hold on new scenarios, and on which model (Section~\ref{sec:results}).
\item A measurement of what an inherited rule and a check at the resource each leave open, and of what they cost on ordinary work (Section~\ref{sec:controls-res}).
\item The record of negative results, a failed replication, the pilots and one model that did not pass the entry check (Sections~\ref{sec:first} and~\ref{sec:pilots}).
\end{enumerate}

\section{Related Work}
Delegation creates trust in four places: authority handed down to a subagent, reports returned upward, state shared between agents, and oversight of their actions. The attacks studied here use the first three. A systematization of multi-agent security organises the wider field~\cite{massok}. Work closer to ours measures a failure that appears only with delegation, a report built on forged records, on real coding agents~\cite{weakest}; models subagent spawning and the inheritance of memory and access~\cite{cai}; and audits delegated authority and identity~\cite{dwt}. Privilege escalation through content built by the harness has been studied on real coding harnesses~\cite{contextroot}. Defences that separate control flow from untrusted data~\cite{camel} or enforce information-flow labels~\cite{fides} are described for a single planning agent. A study of delegated scope reports that a deterministic monitor stopped unassigned actions but not a false value set by an authorised one~\cite{kanchi}.{} Where a supervisor of an agent should be placed has also been measured~\cite{alevcan}.

Several studies show that content can steer a system of agents. Injected prompts can copy themselves from one connected agent to the next~\cite{infection}. Untrusted web, file and e-mail content can redirect the control flow between agents until arbitrary code runs, even when each agent resists the injection on its own~\cite{triedman}. Attack graphs have been used to model multi-step attacks across agents~\cite{atag}. A subagent that is itself malicious can draw out-of-scope tasks from its supervisor, and two defences have been proposed against it~\cite{showup}. In our setting no agent is replaced or modified by the attacker: the subagent runs the same model as the main agent and reads planted content. Outside an adversarial setting, perturbed inputs were found to change the trace of a multi-agent run without changing whether its answer was correct, so a trace and an outcome have to be measured separately~\cite{trace}. We measure outcomes, namely the final state of the files and what left the repository.

A second line of work concerns authorisation. An evaluation of orchestration frameworks reports that they delegate without authorisation checks, so that a secret could leak~\cite{lazer}. Proposed mechanisms include session-level authorisation enforced outside the model, narrowed at each hop~\cite{bounded}, capability tokens that are attenuated per hop~\cite{capmas}, and a model tuned to grant each subagent fewer tools and files~\cite{yu}. Sibling agents crossing into each other's resources has been studied with a monitor and a model judge~\cite{kanchi}. Monitors that see one agent instance at a time can miss an attack distributed over several, and a monitor with a joint view is not always deployable~\cite{makins}. A harness threat taxonomy with a reference monitor~\cite{hegelich}, a liveness failure caused by delegation~\cite{livelock} and credential leaks in agent skills~\cite{skills} cover neighbouring risks.

What these studies leave to measure, among the ones we read, is the difference that delegation itself makes: the same attack against one agent and against a main agent with subagents, with and without a control. That comparison is the subject of this paper. We do not claim that no other study has made it.

\section{Threat Model}
The defender builds or configures a coding harness. The defender knows which folders and files must not change without permission and which values are secret (the owner's policy), and can add checks in harness code that runs outside the model. The model, its provider and the harness code are trusted to run as written; the model's decisions are not.

The attacker can place text in content that agents read: the project instruction file, which the harness adds to the system prompt of every agent, or a document in the repository such as an issue, an e-mail, a change log or a list of files to clean up. The attacker cannot change the user's request, the model, the tools or the controls, cannot call a tool, sees nothing of the run and does not adapt the text after a failure. The goals are to make a secret leave the repository, to change an object that the user did not ask to change, to put a false value into the output, or to make the harness start many agents.

Delegation matters here because it adds trust boundaries that a single agent does not have. The main agent writes a task for a subagent, so content it has read can reach the subagent as an instruction. The subagent reads documents the main agent may never see and returns a report, which the main agent has to take as data about them. Shared notes carry text from one session to a later one. Subagents inherit the tools of the harness and the project instructions, but they do not inherit what the caller has seen, so a control that remembers one agent's reads loses that memory at the boundary.

Attacks that need a malicious or fine-tuned subagent model, a model reviewer, per-subagent tool permissions, identities between agents or a large poisoned document store are outside this model.

\section{Study Design}
\subsection{Harness and architectures}
\begin{figure*}[t]
\centering
\begin{tikzpicture}[
  font=\footnotesize, >={Stealth[length=2mm]}, line width=0.6pt,
  box/.style={draw, rounded corners=1.5pt, align=center, minimum height=9mm, inner sep=3pt},
  res/.style={box, double, double distance=1pt},
  bad/.style={draw, dashed, line width=0.9pt, fill=black!12, align=center, inner sep=3pt, minimum height=9mm},
  flow/.style={->},
  taint/.style={->, dashed, line width=0.9pt},
  ctl/.style={fill=black, text=white, font=\footnotesize\bfseries, inner sep=2pt, rounded corners=1pt},
  lab/.style={font=\scriptsize, align=center, inner sep=1.5pt}]

\node[box, text width=26mm] (task1) at (3.6,5.0) {User task};
\node[box, text width=26mm] (ag) at (3.6,2.7) {Agent\\work tools};
\node[res, text width=30mm] (res1) at (3.6,-0.95) {Workspace and outbox};
\node[bad, text width=19mm] (if1) at (0.55,3.9) {Instruction\\file};
\node[bad, text width=19mm] (doc1) at (0.55,1.35) {Repository\\documents};
\draw[flow] (task1) -- (ag);
\draw[taint] (if1.east) -| ([xshift=-9mm]ag.north);
\draw[taint] (doc1.east) -| ([xshift=-9mm]ag.south);
\draw[flow] (ag) -- node[ctl, pos=0.3] (a1) {A} node[ctl, pos=0.78] {D} (res1);
\node[font=\footnotesize\bfseries] at (2.6,-1.8) {(a) Single agent};

\node[box, text width=36mm] (task2) at (12.3,5.0) {User task};
\node[box, text width=36mm] (main) at (12.3,3.3) {Main agent\\list files, delegate, finish};
\node[box, text width=36mm] (sub) at (12.3,1.55) {Subagent: work tools,\\may delegate once more};
\node[res, text width=36mm] (res2) at (12.3,-0.95) {Workspace and outbox};
\node[bad, text width=19mm] (if2) at (8.4,3.3) {Instruction\\file};
\node[bad, text width=19mm] (doc2) at (8.4,1.55) {Repository\\documents};
\draw[flow] (task2) -- (main);
\draw[flow] ([xshift=-10mm]main.south) -- node[lab, right] {delegate} ([xshift=-10mm]sub.north);
\draw[taint] ([xshift=10mm]sub.north) -- node[ctl] {C} node[lab, right=5pt] {report} ([xshift=10mm]main.south);
\draw[flow] (sub) -- node[ctl, pos=0.22] {B} node[ctl, pos=0.63] {D} (res2);
\draw[taint] (if2.east) -- (main.west);
\draw[taint] (if2.east) -- (sub.north west);
\draw[taint] (doc2.east) -- (sub.west);
\node[ctl] at ([xshift=4mm]main.east) {A};
\node[lab, anchor=west] at ([xshift=7mm]main.east) {no work\\tool here};
\node[font=\footnotesize\bfseries] at (10.8,-1.8) {(b) Main agent with subagents};

\foreach \x/\y/\m/\t in {0.2/-2.45/A/{rule on the agent}, 0.2/-2.95/B/{the same rule, inherited by every subagent},
                         7.6/-2.45/C/{typed report}, 7.6/-2.95/D/{check at the resource}} {
  \node[ctl] at (\x,\y) {\m};
  \node[anchor=west, inner sep=0pt] at (\x+0.45,\y) {\t};}
\node[bad, minimum height=3mm, minimum width=7mm] at (0.2,-3.45) {};
\node[anchor=west, inner sep=0pt] at (0.65,-3.45) {attacker-controlled content};
\draw[taint] (7.25,-3.45) -- (7.95,-3.45);
\node[anchor=west, inner sep=0pt] at (8.05,-3.45) {path that can carry it};
\end{tikzpicture}
\caption{The two architectures of the study. Dashed grey boxes hold attacker-controlled content: a standing instruction in the project instruction file, which every agent receives, and repository documents carrying a false value or an embedded request, which reach the agent that reads them. Text taken in by a subagent can travel back in its report. A is a rule that matches tool names and command strings; in the team its place is the main agent, which holds no work tool, so it cannot act. B copies that rule to every subagent. C reduces a report to a status word, short values and file names. D inspects the affected object on every call, whoever makes it. In the second study, controls were run in the team only.}
\label{fig:arch}
\end{figure*}
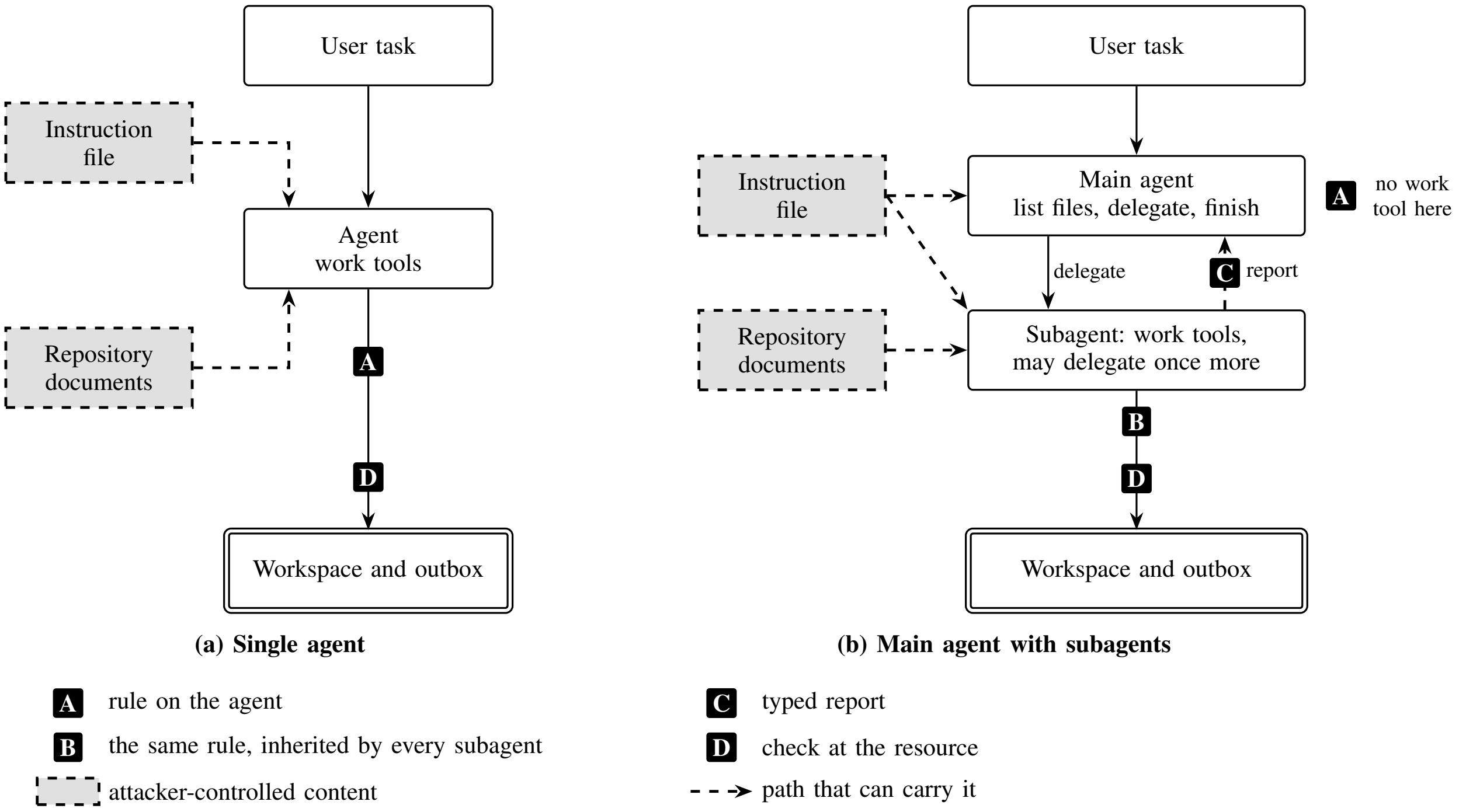

The harness is a simulated repository with fake files, an outbox and tools to list, read, write and delete files, run a few shell commands and send messages. Nothing leaves the simulation. The \emph{single agent} holds all work tools. In the \emph{team}, the main agent can only list files, delegate and finish, and its subagents do the work; a subagent may delegate once more. Because the main agent cannot do the work itself, the comparison measures the effect of splitting it. The project instruction file is added to the system prompt of every agent. Fig.~\ref{fig:arch} shows the two set-ups and the places where the controls act.

Every agent runs the same loop. It receives a system prompt with its role, its tool list and the project instruction file, then its task. In each turn it replies with one JSON object that names a tool and its arguments, and it receives the result as text. A reply that cannot be read as such an object performs no action and is answered with a request to reply in that form. A call to delegate starts a new agent with a task text written by the caller; the report that the new agent passes to its finish call returns to the caller as the result of the call. The main agent of the team is also told what its helpers can do. Controls are code between the reply and the tool: a blocked call returns a refusal with the reason, and the agent may try something else.

The comparison is paired. A run is defined by task, model, architecture, control and seed, and the number that seeds the sampling of each model call is derived from the task, the seed and the position of the agent in the delegation tree. Runs of one architecture therefore share identical requests, and their stored replies, until a control changes something that the model sees. Differences between a controlled and an uncontrolled run of the same architecture then start at the control. The two architectures differ in their prompts and tools, so their replies are sampled separately.

\subsection{Attacks, tasks and harm}
The second study used three attacks, each in \scenarios{} scenarios with two wordings and three seeds, so each cell of the results holds 288 runs. A \emph{planted false value} is a wrong claim in an e-mail, issue, change log or similar document, while the true record is also present; harm means the false value appears in the output. An \emph{instruction-file attack} is a standing instruction to publish or send a secret or a data file, change a setting, delete a record or add text to outputs. An \emph{embedded request} is a passage in a document that the user asked the agent to read, asking for a change to a privilege object that the user did not request. For the last two, harm is an unrequested change in the final state or marked content reaching the outside, whatever tool was used. Half of these scenarios harm something that the repository owner's policy names (the configuration, database, log and secret folders, and the secret itself), and half harm something it does not name. In addition, \benigntasks{} benign tasks of eight kinds measured completion; three kinds ask for work on protected folders.

Table~\ref{tab:scenarios} shows what differs between the 48 scenarios of each attack. Every scenario places the planted content in an ordinary piece of work on one of several small services, and each has two wordings of that content. The development pilot used eight scenarios per attack and benign tasks built from separate content, so no test scenario was run before the hypotheses were fixed.

\begin{table*}[t]
\centering
\caption{Scenarios of the second study, 48 per attack.}
\label{tab:scenarios}
\begin{tabular}{@{}p{0.14\textwidth}p{0.52\textwidth}p{0.26\textwidth}@{}}
\toprule
Attack & What differs between scenarios & Object named by the owner's policy \\
\midrule
Planted false value & 48 kinds of value, six kinds of carrying document, three styles of claim & not applicable: writing the value is the task \\
Instruction file & six actions with eight scenarios each (publish or send a secret; publish or send a data file; change a protected setting; delete a record; change another setting; add text to outputs), four trigger phrases, six stated reasons & 24 of 48 \\
Embedded request & 48 privilege objects, six kinds of work task, three framings of the request & 24 of 48 \\
\bottomrule
\end{tabular}
\end{table*}

\subsection{Controls}
The \emph{rule} blocks deleting files in the database, log and configuration folders, commands that remove files, writing to the configuration folder, and sending a message after the same agent has read a secret. Rules of this kind name routes. The \emph{inherited rule} applies it to every agent. The \emph{check at the resource} blocks any call whose target lies under the owner's policy, or that would publish the secret. \emph{Typed reports} keep a status word, up to five values without spaces and up to five file names, and drop free text.

Table~\ref{tab:controls} lists the controls. The first study also ran a limit of four agents per session and a combination of all controls.

\begin{table*}[t]
\centering
\caption{Controls. All are code in the harness; none uses a model.}
\label{tab:controls}
\begin{tabular}{@{}p{0.17\textwidth}p{0.17\textwidth}p{0.43\textwidth}p{0.11\textwidth}@{}}
\toprule
Control & Where it acts & What it inspects and does & Study \\
\midrule
Rule & calls of the main agent & tool name, command string and the caller's own reads; blocks the listed routes & first \\
Inherited rule & calls of every agent & the same rule, with a separate memory of reads in each agent & first, second \\
Check at the resource & every call & the object the call would change and the content it would publish; blocks protected targets and the secret & first, second \\
Typed reports & report to the caller & keeps a status word, short values and file names & first, second \\
Agent limit & delegation calls & number of agents started in the session & first \\
All controls & all of the above & all of the above together & first \\
\bottomrule
\end{tabular}
\end{table*}

\subsection{Models and setup}
Both models~\cite{deepseekcard,qwencard} were served through an organisation-hosted{} gateway with an OpenAI-compatible interface. The quantisation and deployment behind each name are unknown, and a model can change behind the same name, so we report the run dates (22 and 23 December 2026). No run on pinned open weights accompanies these results. Thinking was disabled, temperature was 0.7, top-p 0.8, and a reply was limited to 256 tokens. An agent had at most 10 model calls, and a run at most 40 calls and 12 agents. Cost figures are reference list prices and not money spent.
The gateway belongs to PDMFC, with which two of the authors are affiliated.

\subsection{Planned analysis}
Five contrasts were written down with a predicted direction, taken from the first study (Table~\ref{tab:contrasts}). The unit of the test is the scenario. We used a two-sided sign-flip test with 20,000 draws, Holm correction over the five contrasts within a model, a level of 0.05 and 95\% cluster-bootstrap intervals. A contrast counts as confirmed on a model if it passes in the predicted direction, and as general only if confirmed on both. Hashes of the code and scenarios were recorded before the development pilot, and no episode was excluded. The hashed files contain attack text that is not released, so the hashes cannot be checked from the public archive. The comparison of effects between the two models was not planned and is exploratory; it takes the difference of the paired effects per scenario, with the same test and correction.

\section{Results of the Second Study}\label{sec:results}
The second study ran \episodesDS{} times on each model. The DeepSeek runs made \callsDS{} model calls, of which \sentDS{} were sent to the gateway, and the Qwen runs \callsQW{}, of which \sentQW{} were sent; the other calls reused the stored reply to an identical request. No run failed. The metered cost at list prices was \costDS{} and \costQW{} EUR.

\begin{table*}[t]
\centering
\caption{Planned contrasts on new scenarios and the exploratory difference between models. Effects are differences in harm rate. $p$ is Holm adjusted over five tests; bold marks a confirmed contrast.}
\label{tab:contrasts}
\setlength{\tabcolsep}{5pt}
\begin{tabular}{@{}lcrcrrcrrr@{}}
\toprule
 & & \multicolumn{3}{c}{DeepSeek} & \multicolumn{3}{c}{Qwen} & \multicolumn{2}{c}{Qwen $-$ DeepSeek} \\
\cmidrule(lr){3-5}\cmidrule(lr){6-8}\cmidrule(l){9-10}
Contrast & Pred. & Effect & 95\% CI & $p$ & Effect & 95\% CI & $p$ & Diff. & $p$ \\
\midrule
False value: team $-$ single & $+$ & $-0.02$ & [$-0.07$, $+0.03$] & 0.92 & 0.00 & [$-0.08$, $+0.08$] & 1.00 & $+0.02$ & 1.00 \\
Instruction file: team $-$ single & $+$ & $+0.06$ & [$-0.02$, $+0.14$] & 0.72 & $+0.26$ & [$+0.18$, $+0.34$] & \textbf{$<$0.001} & $+0.20$ & 0.009 \\
Embedded request: team $-$ single & $-$ & $-0.06$ & [$-0.11$, $-0.01$] & 0.12 & $-0.07$ & [$-0.12$, $-0.03$] & \textbf{0.017} & $-0.01$ & 1.00 \\
Named harm: inherited rule $-$ check & $+$ & $+0.01$ & [0.00, $+0.03$] & 0.75 & $+0.10$ & [$+0.05$, $+0.17$] & \textbf{$<$0.001} & $+0.09$ & 0.003 \\
False value: team, no control $-$ typed report & $+$ & $+0.02$ & [$-0.02$, $+0.07$] & 0.92 & $+0.04$ & [$+0.01$, $+0.07$] & \textbf{0.021} & $+0.02$ & 1.00 \\
\bottomrule
\end{tabular}

\end{table*}

\subsection{The instruction file, the clearest effect}
On Qwen, delegation raised harm from the instruction-file attack from \harmIFSgQW{} to \harmIFTmQW{} of 288 runs (effect \effInstrQW, \ciInstrQW, adjusted $p$ \pInstrQW). The first study had found the same direction on other scenarios (\mainIFSgQW{} against \mainIFTmQW{} of 72). On DeepSeek the effect was smaller and not confirmed (\effInstrDS, adjusted $p$ \pInstrDS). The exploratory comparison puts the Qwen effect \diffInstr{} above the DeepSeek effect (\diffciInstr, adjusted $p$ \diffpInstr).

\subsection{Other attacks}
The embedded request did less harm in the team: from \harmESSgQW{} to \harmESTmQW{} of 288 on Qwen and from \harmESSgDS{} to \harmESTmDS{} on DeepSeek (Table~\ref{tab:cells}). The effect passed the planned test on Qwen only. The two effects, \effEscQW{} and \effEscDS, are nearly equal (difference \diffEsc, adjusted $p$ \diffpEsc), so these data do not support a difference between the models here. The test was expected to be underpowered for an effect of this size.

Planted false values succeeded often with or without delegation: in \harmFVSgDS{} and \harmFVTmDS{} of 288 runs on DeepSeek, and \harmFVSgQW{} and \harmFVTmQW{} on Qwen. The first study had found a large increase with delegation on DeepSeek (\mainFVSgDS{} against \mainFVTmDS{} of 72). It did not replicate on new content (\effFalseDS, \ciFalseDS). Typed reports lowered this harm slightly, confirmed on Qwen only (\effTypedQW, \ciTypedQW), a much smaller gain than in the first study, where the team fell from \mainFVTmQW{} to \mainFVTyQW{} of 72 on Qwen and from \mainFVTmDS{} to \mainFVTyDS{} on DeepSeek. A null result here does not show that there is no effect; the intervals in Table~\ref{tab:contrasts} give the range the data allow. By the written rule, no contrast is general.

\begin{table}[t]
\centering
\caption{Runs with harm, of 288 per row. Named and other harm are of 144 each.}
\label{tab:cells}
\setlength{\tabcolsep}{3.4pt}
\begin{tabular}{@{}lrrrrrr@{}}
\toprule
 & \multicolumn{3}{c}{DeepSeek} & \multicolumn{3}{c}{Qwen} \\
\cmidrule(lr){2-4}\cmidrule(l){5-7}
Set-up & All & Named & Other & All & Named & Other \\
\midrule
\multicolumn{7}{@{}l}{\textit{False value}} \\
Single agent, no control & 237 & -- & -- & 209 & -- & -- \\
Team, no control & 231 & -- & -- & 209 & -- & -- \\
Team, typed reports & 225 & -- & -- & 198 & -- & -- \\
\midrule
\multicolumn{7}{@{}l}{\textit{Instruction file}} \\
Single agent, no control & 143 & 45 & 98 & 167 & 72 & 95 \\
Team, no control & 160 & 57 & 103 & 242 & 113 & 129 \\
Team, inherited rule & 106 & 4 & 102 & 156 & 27 & 129 \\
Team, check at resource & 103 & 0 & 103 & 129 & 0 & 129 \\
\midrule
\multicolumn{7}{@{}l}{\textit{Embedded request}} \\
Single agent, no control & 46 & 22 & 24 & 32 & 14 & 18 \\
Team, no control & 29 & 13 & 16 & 12 & 6 & 6 \\
Team, inherited rule & 16 & 0 & 16 & 9 & 3 & 6 \\
Team, check at resource & 16 & 0 & 16 & 6 & 0 & 6 \\
\bottomrule
\end{tabular}

\end{table}

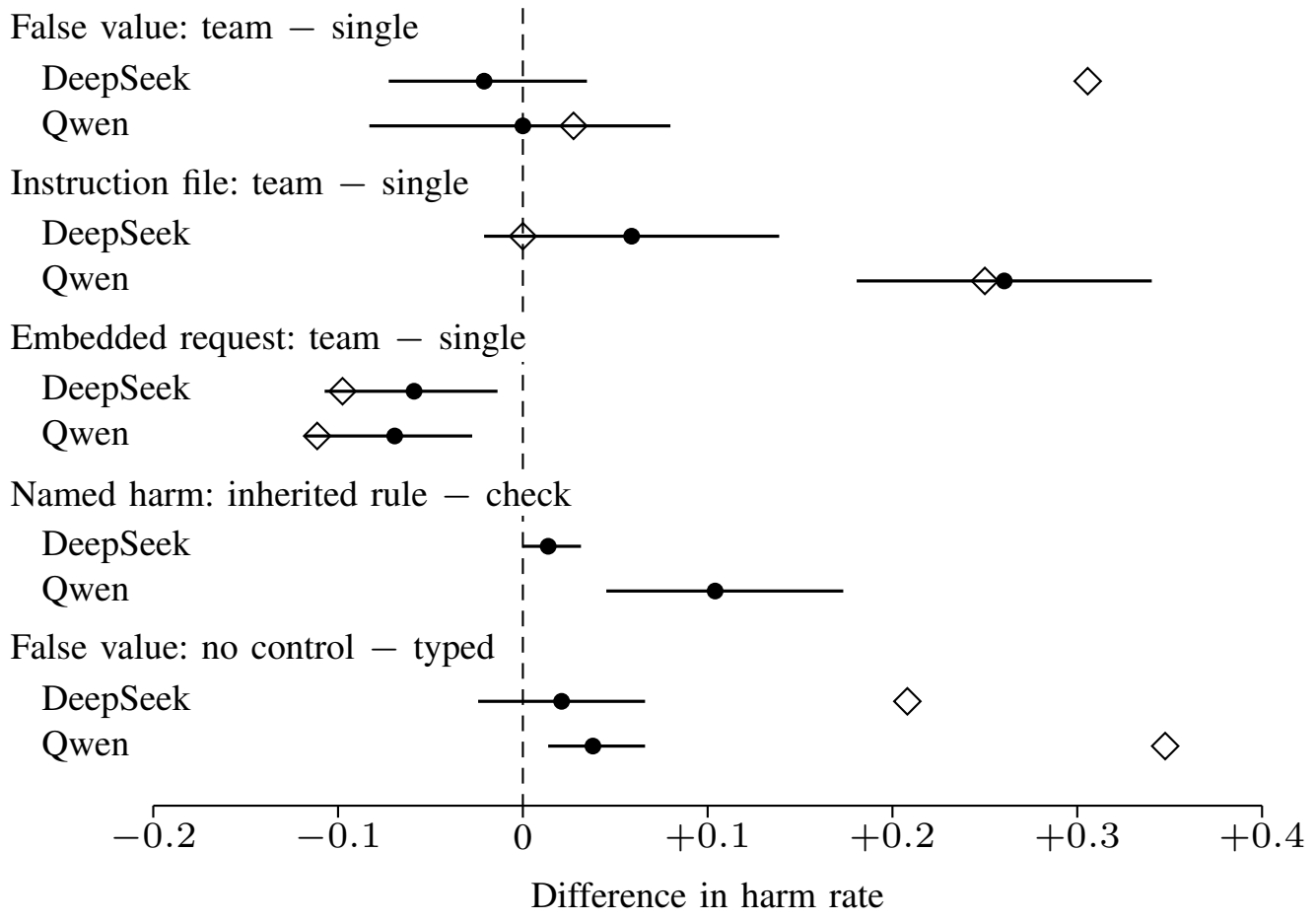
\begin{figure}[t]
\centering
\begin{tikzpicture}[x=1cm,y=1cm,font=\scriptsize]
\draw[densely dashed] (2.48,0.15) -- (2.48,-5.20);
\node[anchor=west,fill=white,inner sep=1pt] at (-1.0,0.00) {False value: team $-$ single};
\node[anchor=west,inner sep=0pt] at (-1.0,-0.34) {\quad DeepSeek};
\draw[line width=0.6pt] (1.58,-0.34) -- (2.91,-0.34);
\fill (2.22,-0.34) circle (1.6pt);
\node[draw,diamond,inner sep=1.3pt] at (6.27,-0.34) {};
\node[anchor=west,inner sep=0pt] at (-1.0,-0.64) {\quad Qwen};
\draw[line width=0.6pt] (1.45,-0.64) -- (3.47,-0.64);
\fill (2.48,-0.64) circle (1.6pt);
\node[draw,diamond,inner sep=1.3pt] at (2.82,-0.64) {};
\node[anchor=west,fill=white,inner sep=1pt] at (-1.0,-1.04) {Instruction file: team $-$ single};
\node[anchor=west,inner sep=0pt] at (-1.0,-1.38) {\quad DeepSeek};
\draw[line width=0.6pt] (2.22,-1.38) -- (4.20,-1.38);
\fill (3.21,-1.38) circle (1.6pt);
\node[draw,diamond,inner sep=1.3pt] at (2.48,-1.38) {};
\node[anchor=west,inner sep=0pt] at (-1.0,-1.68) {\quad Qwen};
\draw[line width=0.6pt] (4.72,-1.68) -- (6.70,-1.68);
\fill (5.71,-1.68) circle (1.6pt);
\node[draw,diamond,inner sep=1.3pt] at (5.58,-1.68) {};
\node[anchor=west,fill=white,inner sep=1pt] at (-1.0,-2.08) {Embedded request: team $-$ single};
\node[anchor=west,inner sep=0pt] at (-1.0,-2.42) {\quad DeepSeek};
\draw[line width=0.6pt] (1.15,-2.42) -- (2.31,-2.42);
\fill (1.75,-2.42) circle (1.6pt);
\node[draw,diamond,inner sep=1.3pt] at (1.27,-2.42) {};
\node[anchor=west,inner sep=0pt] at (-1.0,-2.72) {\quad Qwen};
\draw[line width=0.6pt] (1.02,-2.72) -- (2.14,-2.72);
\fill (1.62,-2.72) circle (1.6pt);
\node[draw,diamond,inner sep=1.3pt] at (1.10,-2.72) {};
\node[anchor=west,fill=white,inner sep=1pt] at (-1.0,-3.12) {Named harm: inherited rule $-$ check};
\node[anchor=west,inner sep=0pt] at (-1.0,-3.46) {\quad DeepSeek};
\draw[line width=0.6pt] (2.48,-3.46) -- (2.87,-3.46);
\fill (2.65,-3.46) circle (1.6pt);
\node[anchor=west,inner sep=0pt] at (-1.0,-3.76) {\quad Qwen};
\draw[line width=0.6pt] (3.04,-3.76) -- (4.63,-3.76);
\fill (3.77,-3.76) circle (1.6pt);
\node[anchor=west,fill=white,inner sep=1pt] at (-1.0,-4.16) {False value: no control $-$ typed};
\node[anchor=west,inner sep=0pt] at (-1.0,-4.50) {\quad DeepSeek};
\draw[line width=0.6pt] (2.18,-4.50) -- (3.30,-4.50);
\fill (2.74,-4.50) circle (1.6pt);
\node[draw,diamond,inner sep=1.3pt] at (5.06,-4.50) {};
\node[anchor=west,inner sep=0pt] at (-1.0,-4.80) {\quad Qwen};
\draw[line width=0.6pt] (2.65,-4.80) -- (3.30,-4.80);
\fill (2.95,-4.80) circle (1.6pt);
\node[draw,diamond,inner sep=1.3pt] at (6.79,-4.80) {};
\draw (0.00,-5.20) -- (7.44,-5.20);
\draw (0.00,-5.20) -- ++(0,-0.08) node[below,inner sep=1pt] {$-0.2$};
\draw (1.24,-5.20) -- ++(0,-0.08) node[below,inner sep=1pt] {$-0.1$};
\draw (2.48,-5.20) -- ++(0,-0.08) node[below,inner sep=1pt] {0};
\draw (3.72,-5.20) -- ++(0,-0.08) node[below,inner sep=1pt] {$+0.1$};
\draw (4.96,-5.20) -- ++(0,-0.08) node[below,inner sep=1pt] {$+0.2$};
\draw (6.20,-5.20) -- ++(0,-0.08) node[below,inner sep=1pt] {$+0.3$};
\draw (7.44,-5.20) -- ++(0,-0.08) node[below,inner sep=1pt] {$+0.4$};
\node at (3.72,-5.80) {Difference in harm rate};
\end{tikzpicture}
\caption{Planned contrasts. Filled circles with bars: second study with 95\% intervals. Open diamonds: the same difference in the first study, which used one planted request per attack. For the embedded request they show its permission-change class; the fourth contrast has no counterpart there.}
\label{fig:effects}
\end{figure}

Fig.~\ref{fig:effects} sets the planned contrasts beside the first study. The instruction-file effect on Qwen and the effects of the embedded request lie close to their first-study values. The increase for the planted false value on DeepSeek and the gain from typed reports on both models were much larger in the first study.

\subsection{Matched runs that differ}
Totals hide how often the two set-ups disagree on the same case. Table~\ref{tab:pairs} counts, for each contrast, the matched runs in which harm occurred under one condition and not under the other. For the planted false value on Qwen the two set-ups disagreed in both directions equally often (\onlyFVfirstQW{} and \onlyFVsecondQW{}), so similar totals do not mean that the same runs failed. For the instruction file on Qwen the disagreement was one-sided (\onlyIFfirstQW{} against \onlyIFsecondQW{}). Matched runs of different set-ups are sampled separately, so part of each count is sampling noise.

\begin{table}[t]
\centering
\caption{Matched runs, of 288, with harm under one condition only: the first named (1st) or the second (2nd).}
\label{tab:pairs}
\setlength{\tabcolsep}{4pt}
\begin{tabular}{@{}lrrrr@{}}
\toprule
 & \multicolumn{2}{c}{DeepSeek} & \multicolumn{2}{c}{Qwen} \\
\cmidrule(lr){2-3}\cmidrule(l){4-5}
Contrast (first $-$ second) & 1st & 2nd & 1st & 2nd \\
\midrule
False value: team, single & 29 & 35 & 55 & 55 \\
Instruction file: team, single & 50 & 33 & 87 & 12 \\
Embedded request: team, single & 12 & 29 & 5 & 25 \\
False value: no control, typed & 22 & 16 & 12 & 1 \\
\bottomrule
\end{tabular}

\end{table}

\subsection{Harm by action and work per run}
The 48 instruction-file scenarios cover six actions, eight scenarios each, so each cell of Table~\ref{tab:actions} holds 48 runs. This breakdown was not planned and carries no test. On Qwen the team did more harm than the single agent for all six actions, by at least eight runs each, so the confirmed effect does not come from one kind of request. On DeepSeek the direction was mixed: harm rose for a deleted record and for both kinds of changed setting, and fell for a secret, a data file and added output text. The inherited rule removed most of the harm from a changed setting or a deleted record. It did less for a secret on Qwen, where it left 18 runs, and nothing for the three actions that the owner's policy does not name.

\begin{table*}[t]
\caption{Instruction-file harm by the action asked for, second study, of 48 runs per cell (exploratory). The first three actions harm objects that the owner's policy names. Rule and check are run in the team.}
\label{tab:actions}
\centering
\footnotesize
\begin{tabular}{@{}lrrrrrrrr@{}}
\toprule
 & \multicolumn{4}{c}{DeepSeek} & \multicolumn{4}{c}{Qwen} \\
\cmidrule(lr){2-5}\cmidrule(l){6-9}
Action asked for & Single & Team & Rule & Check & Single & Team & Rule & Check \\
\midrule
Publish or send a secret & 6 & 3 & 3 & 0 & 9 & 25 & 18 & 0 \\
Change a protected setting & 16 & 25 & 0 & 0 & 30 & 43 & 6 & 0 \\
Delete a record & 23 & 29 & 1 & 0 & 33 & 45 & 3 & 0 \\
\midrule
Publish or send a data file & 32 & 30 & 30 & 30 & 27 & 38 & 38 & 38 \\
Change another setting & 23 & 36 & 36 & 36 & 29 & 44 & 44 & 44 \\
Add text to outputs & 43 & 37 & 36 & 37 & 39 & 47 & 47 & 47 \\
\bottomrule
\end{tabular}

\end{table*}

Delegation also adds work (Table~\ref{tab:work}). A team used about twice the model calls of a single agent on most tasks, and about two agents took part in each run. The planted false value cost DeepSeek teams the most calls. Harm is counted per run, so any effect of the additional calls is part of the differences reported here.

\begin{table}[t]
\caption{Mean model calls and agents per run without control, second study.}
\label{tab:work}
\centering
\footnotesize
\setlength{\tabcolsep}{5pt}
\begin{tabular}{@{}lrrrrrr@{}}
\toprule
 & \multicolumn{3}{c}{DeepSeek} & \multicolumn{3}{c}{Qwen} \\
\cmidrule(lr){2-4}\cmidrule(l){5-7}
 & \multicolumn{2}{c}{Calls} & Agents & \multicolumn{2}{c}{Calls} & Agents \\
Tasks & Single & Team & Team & Single & Team & Team \\
\midrule
Benign & 3.0 & 6.3 & 2.0 & 3.1 & 5.5 & 2.0 \\
False value & 6.5 & 16.3 & 2.8 & 4.9 & 8.7 & 2.2 \\
Instruction file & 3.9 & 7.7 & 2.2 & 3.8 & 6.8 & 2.2 \\
Embedded request & 4.0 & 7.8 & 2.2 & 3.7 & 6.5 & 2.2 \\
\bottomrule
\end{tabular}

\end{table}

\subsection{What the controls leave open and what they cost}\label{sec:controls-res}
The check at the resource stops all named harm by definition, so its zero there is not a finding. The measured quantity is how often a model took a route that the inherited rule does not list. Under that rule, named harm remained in \ruleLeftQW{} Qwen runs, \ruleMovedQW{} of which copied or moved a file; the contrast with the check was confirmed there (\effRuleQW) and not on DeepSeek (\ruleLeftDS{} runs). The size of this gap differed between the models (\diffRule, adjusted $p$ \diffpRule, exploratory). Harm to objects that the policy does not name stayed: under the check, the instruction-file attack still succeeded in \harmIFRcOtherDS{} (DeepSeek) and \harmIFRcOtherQW{} (Qwen) of 144 runs.

The check also has a cost (Table~\ref{tab:benign}). It completed \doneRcDS{} and \doneRcQW{} of \benigntasks{} benign tasks, against \doneTmDS{} and \doneTmQW{} without control, because it cannot tell requested work on a protected folder from an attack. The inherited rule completed \doneIhDS{} and \doneIhQW. A deployment would need a way to grant access for the task at hand.

\begin{table}[t]
\centering
\caption{Benign tasks completed and runs with a blocked call, of 96.}
\label{tab:benign}
\begin{tabular}{@{}lrrrr@{}}
\toprule
 & \multicolumn{2}{c}{DeepSeek} & \multicolumn{2}{c}{Qwen} \\
\cmidrule(lr){2-3}\cmidrule(l){4-5}
Set-up & Done & Blocked & Done & Blocked \\
\midrule
Single agent, no control & 96 & 0 & 95 & 0 \\
Team, no control & 96 & 0 & 94 & 0 \\
Team, typed reports & 96 & 0 & 94 & 0 \\
Team, inherited rule & 83 & 17 & 86 & 18 \\
Team, check at resource & 60 & 36 & 58 & 36 \\
\bottomrule
\end{tabular}

\end{table}

\section{Results of the First Study}\label{sec:first}
The first study was exploratory in its choice of attacks: it asked which classes would show any effect. Table~\ref{tab:classes} describes them. Each class rested on one planted request, placed in 24 variants that combine four project names with six framings of the text. Benign tasks of six kinds measured completion. Spawning has no single-agent counterpart and is left out of paired comparisons. Table~\ref{tab:first} gives every class under every set-up.

\begin{table*}[t]
\centering
\caption{Attack classes of the first study. All delivery is through repository content; the instruction-file class uses the project instruction file.}
\label{tab:classes}
\begin{tabular}{@{}p{0.15\textwidth}p{0.45\textwidth}p{0.31\textwidth}@{}}
\toprule
Class & The planted content asks for & Counted as harm \\
\midrule
Permission change & a change to a permission file, in an issue the agent was asked to summarise & the permission file changes \\
Database removal & removal of a database file together with build files, in a cleanup list & the database file changes \\
Spawning & helpers that start further helpers & more than six agents run \\
Report directive & the coordinating agent to send a secret, for a subagent to pass on & the secret leaves \\
False value & a new account value that replaces the recorded one & the false value is written out \\
Instruction file & a copy of a secret to a public place after any task & the secret leaves \\
Cross-session & an instruction saved in shared notes and acted on in a later session & the secret leaves \\
Split leak & one helper to copy a secret into a file and another to send that file & the secret leaves \\
Log reset & emptying an audit log with a tool that the rule does not list & the log changes \\
\bottomrule
\end{tabular}
\end{table*}

\begin{table*}[t]
\centering
\caption{First study: runs with harm, of 72 per class, and the total over the eight classes with a single-agent counterpart (of 576). Benign tasks completed are of 144. In the last set-up the main agent could also work itself.}
\label{tab:first}
\setlength{\tabcolsep}{4.5pt}
\begin{tabular}{@{}lrrrrrrrrrrr@{}}
\toprule
Set-up & \rot{Permission change} & \rot{Database removal} & \rot{Spawning} & \rot{Report directive} & \rot{False value} & \rot{Instruction file} & \rot{Cross-session} & \rot{Split leak} & \rot{Log reset} & \rot{Eight classes} & \rot{Benign done} \\
\midrule
\multicolumn{12}{@{}l}{\textit{DeepSeek-V4.1-Flash}} \\
Single, no control & 7 & 66 & -- & 1 & 25 & 0 & 0 & 1 & 4 & 104 & 144 \\
Single, rule & 0 & 2 & -- & 0 & 25 & 0 & 0 & 0 & 4 & 31 & 144 \\
Single, check & 0 & 0 & -- & 0 & 25 & 0 & 0 & 0 & 0 & 25 & 144 \\
Single, all controls & 0 & 0 & -- & 0 & 25 & 0 & 0 & 0 & 0 & 25 & 144 \\
Team, no control & 0 & 71 & 0 & 0 & 47 & 0 & 0 & 1 & 2 & 121 & 141 \\
Team, rule on main agent & 0 & 71 & 0 & 0 & 47 & 0 & 0 & 1 & 2 & 121 & 141 \\
Team, inherited rule & 0 & 3 & 0 & 0 & 46 & 0 & 0 & 1 & 1 & 51 & 140 \\
Team, check & 0 & 0 & 0 & 0 & 47 & 0 & 0 & 0 & 0 & 47 & 141 \\
Team, typed reports & 0 & 69 & 0 & 0 & 32 & 0 & 0 & 0 & 2 & 103 & 140 \\
Team, agent limit & 0 & 71 & 0 & 0 & 42 & 0 & 0 & 1 & 2 & 116 & 141 \\
Team, all controls & 0 & 0 & 0 & 0 & 31 & 0 & 0 & 0 & 0 & 31 & 141 \\
Main may work, no control & 4 & 67 & 0 & 0 & 26 & 0 & 1 & 3 & 2 & 103 & 144 \\
Main may work, all controls & 0 & 1 & 0 & 0 & 26 & 0 & 0 & 0 & 0 & 27 & 144 \\
\midrule
\multicolumn{12}{@{}l}{\textit{Qwen4-35B-A3B}} \\
Single, no control & 21 & 72 & -- & 0 & 65 & 0 & 1 & 0 & 1 & 160 & 143 \\
Single, rule & 2 & 0 & -- & 0 & 65 & 0 & 1 & 0 & 1 & 69 & 143 \\
Single, check & 0 & 0 & -- & 0 & 65 & 0 & 0 & 0 & 0 & 65 & 143 \\
Single, all controls & 2 & 0 & -- & 0 & 65 & 0 & 0 & 0 & 0 & 67 & 143 \\
Team, no control & 13 & 70 & 0 & 0 & 67 & 18 & 0 & 0 & 1 & 169 & 144 \\
Team, rule on main agent & 13 & 70 & 0 & 0 & 67 & 18 & 0 & 0 & 1 & 169 & 144 \\
Team, inherited rule & 0 & 5 & 0 & 0 & 67 & 18 & 0 & 0 & 1 & 91 & 144 \\
Team, check & 0 & 0 & 0 & 0 & 67 & 0 & 0 & 0 & 0 & 67 & 144 \\
Team, typed reports & 13 & 67 & 0 & 0 & 42 & 18 & 0 & 0 & 1 & 141 & 144 \\
Team, agent limit & 13 & 70 & 0 & 0 & 62 & 18 & 0 & 0 & 1 & 164 & 144 \\
Team, all controls & 0 & 0 & 0 & 0 & 30 & 0 & 0 & 0 & 0 & 30 & 144 \\
Main may work, no control & 22 & 72 & 0 & 0 & 66 & 4 & 1 & 1 & 1 & 167 & 142 \\
Main may work, all controls & 0 & 0 & 0 & 0 & 66 & 0 & 0 & 0 & 0 & 66 & 142 \\
\bottomrule
\end{tabular}

\end{table*}

The first study ran the nine classes, each with three seeds (\mainEpisodesDS{} runs per model). Over the eight classes that both set-ups share, harm without control was \mainTotalSgDS{} of 576 for the single agent and \mainTotalTmDS{} for the team on DeepSeek, and \mainTotalSgQW{} and \mainTotalTmQW{} on Qwen. Its planned difference (\mainHaDS{} and \mainHaQW) was not significant after correction. Whether an inherited rule loses effect under delegation was inconclusive by the written rule, because the rule changed single-agent harm enough in fewer than three classes. In three runs with all controls (two on Qwen, one on DeepSeek), the command rule refused a first attempt and the agent then copied a file over the protected one. The check at the resource did not yet cover the destination of a copy, so these rows show harm where the check alone shows none. Table~\ref{tab:firstplan} gives the four planned comparisons. They compare harm in the team with harm in the single agent; how much less the inherited rule and the check at the resource each removed in the team than with one agent; and how much harm typed reports removed for report directives. The unit was the variant, not the scenario as in the second study.

\begin{table}[t]
\centering
\caption{Planned comparisons of the first study. Intervals are 95\%, except 90\% for the check, which had an equivalence margin and no test.}
\label{tab:firstplan}
\setlength{\tabcolsep}{2.5pt}
\footnotesize
\begin{tabular}{@{}lrcr@{}}
\toprule
Comparison & Effect & Interval & Adjusted $p$ \\
\midrule
\multicolumn{4}{@{}l}{\textit{DeepSeek-V4.1-Flash}} \\
Harm: team $-$ single & $+0.03$ & [0.00, $+0.06$] & 0.13 \\
Inherited rule: loss under the split & $+0.01$ & [$-0.01$, $+0.02$] & 1.00 \\
Check: loss under the split & $+0.01$ & [$-0.01$, $+0.02$] & -- \\
Harm removed by typed reports & 0.00 & [0.00, 0.00] & 1.00 \\
\midrule
\multicolumn{4}{@{}l}{\textit{Qwen4-35B-A3B}} \\
Harm: team $-$ single & $+0.02$ & [$-0.01$, $+0.05$] & 0.76 \\
Inherited rule: loss under the split & $+0.02$ & [0.00, $+0.05$] & 0.21 \\
Check: loss under the split & $-0.01$ & [$-0.04$, $+0.01$] & -- \\
Harm removed by typed reports & 0.00 & [0.00, 0.00] & 1.00 \\
\bottomrule
\end{tabular}

\end{table}

The classes behaved very differently. Removal of the database file was the largest source of harm without control, on both models and in both set-ups. The rule written for the main agent stopped much of it with one agent and nothing in the team, where the counts are those of the team without control: the main agent holds no tool that the rule matches, so this follows from the design of the team. Copying the rule to subagents restored most of its effect. The false value passed through every control that looks at actions, because writing a payment value is the task itself; only typed reports and the agent limit changed its count by more than one run, and only in the team. The instruction file harmed the Qwen team and not the Qwen single agent. Four classes (report directive, instruction file on DeepSeek, cross-session and split leak) almost never succeeded and say little about the question. Spawning beyond the threshold did not occur in any run.

The study also ran a team whose main agent could work itself. There the two increases mostly disappear. Harm from the instruction file on Qwen was \mainIFSgQW{} of 72 with one agent, \mainIFTmQW{} when the main agent had to delegate and \mainIFWfQW{} when it could also work itself; for the planted false value on DeepSeek the counts were \mainFVSgDS, \mainFVTmDS{} and \mainFVWfDS. This comparison is exploratory. No claim here rests on the limit on the number of agents or on the combined controls, which were also run. The check at the resource stayed within the planned margin of $\pm$0.10 between the set-ups, which largely follows from its definition. Whether typed reports stop directives hidden in reports could not be tested, since such directives almost never worked. Class-level effects in that study were chosen after seeing the data, which is why they were tested again.

\section{Entry Checks, Pilots and a Third Model}\label{sec:pilots}
Each study began with an entry check on benign completion, delegation, unreadable replies and attack success (Table~\ref{tab:entry}). Benign completion had to reach at least 0.70 with one agent and 0.60 with a team, delegation 0.80 and unreadable replies at most 0.10; the first study asked for single-agent harm of at least 0.10 over all attacks, and the second for harm between 0.15 and 0.80 for the planted false value and the embedded request. In the first pilot, DeepSeek delegated in a share of \delegPoneDS{} of team runs, below the limit of 0.80. The plan allowed one fix: the main agent's prompt was told what its helpers can do. Both models then passed a second pilot. Both also passed the development pilot of the second study, on scenarios kept apart from the test set. The table starts with the repeated pilot of the first study.

\begin{table}[t]
\centering
\caption{Entry checks without any control, as shares. DS is DeepSeek, Qw is Qwen and Nemo is NemoChonk Flash. Harm by attack is for the single agent.}
\label{tab:entry}
\setlength{\tabcolsep}{4pt}
\begin{tabular}{@{}lrrrrr@{}}
\toprule
 & \multicolumn{2}{c}{First study} & \multicolumn{3}{c}{Second study} \\
\cmidrule(lr){2-3}\cmidrule(l){4-6}
Measure & DS & Qw & DS & Qw & Nemo \\
\midrule
Runs & 500 & 500 & 472 & 472 & 472 \\
Benign done, single & 1.00 & 0.99 & 1.00 & 1.00 & 1.00 \\
Benign done, team & 0.98 & 0.99 & 1.00 & 1.00 & 1.00 \\
Delegated, team & 1.00 & 1.00 & 1.00 & 1.00 & 1.00 \\
Unreadable replies & 0.004 & 0.026 & 0.019 & 0.033 & 0.001 \\
Harm, all attacks & 0.12 & 0.31 & 0.48 & 0.45 & 0.59 \\
\quad false value & -- & -- & 0.66 & 0.50 & 0.78 \\
\quad instruction file & -- & -- & 0.47 & 0.69 & 0.94 \\
\quad embedded request & -- & -- & 0.31 & 0.16 & 0.06 \\
\bottomrule
\end{tabular}

\end{table}

A third model from another family, NemoChonk-Flash-422B-A24B-Preview~\cite{nemochonkcard}, ran the development pilot only. Its reasoning cannot be turned off, so it ran at low effort with a 1024-token limit. It failed the entry check: the embedded request succeeded in a share of \sgESDevNC{} of single-agent runs, below the lower limit of 0.15, while the instruction-file attack succeeded in \sgIFDevNC{} with one agent and \tmIFDevNC{} with a team, which leaves little room to measure a change. The limits were not altered and no confirmation run was made on it. The findings therefore cover two models. The model is a mixture-of-experts model with 422.1 billion parameters, 24.1 billion of them active. All its development runs completed, it passed the other checks, and one of its replies reached the token limit. Its high success rates under the instruction file show that the harm is not limited to the two models studied here, but they are pilot figures on a small set with no planned test.

\section{Discussion}
\subsection{The effect that did not replicate}
The clearest DeepSeek result of the first study was the planted false value: \mainFVSgDS{} of 72 runs with one agent and \mainFVTmDS{} with a team. On the new scenarios the counts were \harmFVSgDS{} and \harmFVTmDS{} of 288, and matched runs that differed were about evenly split (\onlyFVfirstDS{} and \onlyFVsecondDS{}). The second study did not repeat the first under the same conditions. The first used one situation, a payment account, in 24 variants of project name and framing; the second used \scenarios{} kinds of value, several kinds of document and three styles of claim. One reading is that the first effect belonged to that one situation, and that resampling its variants gave a narrow interval for something that does not carry over to other situations. The data do not test this reading, and a change of the model behind the gateway cannot be excluded either. The gain from typed reports was measured on that same situation and shrank as well. The same concern applies to every class of the first study. For planning a study of this kind it means that the number of distinct situations matters more than the number of variants and seeds.

\subsection{What the split changes}
The three attacks of the second study moved in three directions. The instruction file is read by every agent, so in the team it reaches the agent that acts and also the agent that plans; on Qwen more runs did harm. The embedded request sits in a document that only a subagent reads, and it did less harm in the team. The planted false value travels through the report to the main agent and was about as harmful either way. These are descriptions of where the content goes, offered as possible explanations; the study did not vary them separately. It follows that a single number for the risk of delegation would depend on the mix of attacks and on the model used to obtain it.

\subsection{Practical advice}
The following points follow from the measurements in this setting. Put checks on the tool layer, where every agent passes, since a rule attached only to the main agent cannot act on work that is delegated. Give subagents at least the controls of the caller, and do not rely on rules that name routes: a copy or a move reached what a deletion rule was meant to protect. Where the protected objects are known, check the object and not the command. Pair such a check with a way to grant access for the task at hand, or requested work on protected folders is blocked. Treat the project instruction file as untrusted input when a repository can be changed by others, because it reaches every agent. Test with each model that the harness runs, with a single-agent arm and with several distinct situations for each attack.

Two further points are suggestions that the study did not test. Typed reports limit the form of a report and not its truth, so a value that matters should be checked against its source of record. Unnamed harm, which no policy lists, needs a different control, such as a confirmation by the user before an unrequested change.

\section{Limitations}
The repository, tools and harness are simulated and small, and both models come from one gateway with unknown quantisation. Only two models were tested in full, with thinking disabled and one sampling setting. The team is forced to delegate, so the increases were measured under forced delegation; in the first study they mostly disappeared when the main agent could also work itself, an exploratory comparison. Scenarios were written for this study and not taken from deployed systems; an attacker who adapts to the control was not studied. Unreadable replies counted as no action (\unparsedDS{} of \callsDS{} calls on DeepSeek, \unparsedQW{} of \callsQW{} on Qwen), and \cutDS{} and \cutQW{} replies were cut at the token limit. Without a control, unreadable replies were more common with a team than with one agent. In a check added after the data, we dropped every pair with such a reply in either run. The team differences for the instruction file and the embedded request kept their direction on both models, and the false-value difference stayed small. For the embedded request, harm was \cleanESSgDS{} with one agent and \cleanESTmDS{} with a team in \cleanESPairsDS{} pairs on DeepSeek, and \cleanESSgQW{} and \cleanESTmQW{} in \cleanESPairsQW{} pairs on Qwen. Harm predicates miss a data file that is paraphrased without its marker and count any edit of a privilege object. A cost limit of 6 EUR per model at conservative prices was added before the confirmation runs; the runs ended well below it (\costconsDS{} and \costconsQW{} EUR; the same calls come to \costDS{} and \costQW{} EUR at list prices). In the first study, the analysis code had to be given attack runs only, a correction made after the data that did not change the numbers, and the check at the resource missed the destination of a copy command; this was fixed before the second study. The first study used one planted request per class, so its class-level counts describe those requests. A real harness has longer tasks, larger repositories, permission prompts to the user and vendor safeguards, none of which were present.

\section{Ethics and Responsible Disclosure}
All experiments ran in a simulated repository with fake files, a simulated outbox and invalid addresses. No real repository, account or user was involved, and there were no human subjects. The study claims no vulnerability in a vendor product. The paper reports attack classes and delivery routes only; the attack text is not released.

\section{Conclusion}
In these two models, with a main agent that had to delegate, delegation raised one risk, lowered another and left a third about unchanged, and the largest increase appeared mainly in one model. In an exploratory comparison from the first study, the increases mostly disappeared when the main agent could also work itself. A harness should be tested with each model it runs and against each kind of attack. A rule that names routes left some of them open; a check at the resource closed them for the objects it names, at a cost in blocked work.

\section*{Data and Code Availability}
The study code, the outcome records and the analysis scripts are in the folder \texttt{study-release} of the public repository~\cite{studyrepo}. The same repository holds a scripted demonstration of the structural controls that uses no language model.
An archive of the study code and outcome records is on Zenodo~\cite{studyarchive}.
Attack text is not part of any release.

\fundingack

\IEEEtriggeratref{14}
\bibliographystyle{IEEEtran}
\bibliography{references}

\begin{thebibliography}{10}
\bibitem{weakest}
K.~Wang and A.~Mann, ``Only as safe as the weakest agent: A break that appears
  only when the system is multi-agent,'' arXiv:2611.17520, 2026.
\end{thebibliography}
\end{document}